\documentclass[lettersize,journal]{IEEEtran}
\usepackage{cite}
\usepackage{amsmath,amssymb,amsfonts}
\IfFileExists{algorithmic.sty}{\usepackage{algorithmic}}{}
\usepackage{graphicx,color}
\usepackage{textcomp}
\def\BibTeX{{\rm B\kern-.05em{\sc i\kern-.025em b}\kern-.08em
		T\kern-.1667em\lower.7ex\hbox{E}\kern-.125emX}}

\usepackage{bm,booktabs}
\usepackage{array}

\usepackage[caption=false,font=footnotesize]{subfig}
\usepackage[hidelinks]{hyperref}
\usepackage{orcidlink}
\hypersetup{pdftitle={Pilot Energy Allocation for Near-Field Physical-Layer Authentication and Range Sensing},
	pdfauthor={Parsa Rajabi, Pejman Moghayyad, Mohammad Reza Abedi, Paeiz Azmi, and Nader Mokari},
	pdfsubject={Near-field physical-layer authentication, finite enrollment, and uplink range sensing}}
\newtheorem{theorem}{Theorem}
\newtheorem{proposition}{Proposition}

\newcommand{\CN}{\mathcal{CN}}
\newcommand{\Fro}{\mathrm F}
\newcommand{\FR}{\mathrm{FR}}
\newcommand{\FA}{\mathrm{FA}}
\newcommand{\dist}{\operatorname{dist}}

\newcommand{\diag}{\operatorname{diag}}
\newcommand{\norm}[1]{\lVert #1\rVert}
\newcommand{\panel}[1]{\subfloat[]{\includegraphics[width=.98\columnwidth]{figures/#1.pdf}}}
\newcommand{\pp}{\bm p}

\newcommand{\yy}{\bm y}
\newcommand{\ee}{\bm e}
\newcommand{\ff}{\bm f}

\begin{document}
	\title{Pilot Energy Allocation for Near-Field Physical-Layer Authentication and Range Sensing}
	\author{Parsa~Rajabi~\orcidlink{0009-0005-4645-9444},
		Pejman~Moghayyad~\orcidlink{0009-0009-4980-1208},
		Mohammad~Reza~Abedi~\orcidlink{0000-0003-4114-1339}~\IEEEmembership{Member,~IEEE},
		Paeiz~Azmi~\orcidlink{0000-0001-9736-3462}~\IEEEmembership{Senior~Member,~IEEE},
		Nader~Mokari~\orcidlink{0000-0001-5364-8888}~\IEEEmembership{Senior~Member,~IEEE}
		\thanks{This work has been submitted to the IEEE for possible publication.
			Copyright may be transferred without notice, after which this version may
			no longer be accessible.}
		\thanks{P. Rajabi, P. Moghayyad, M. R. Abedi, P. Azmi, and N. Mokari are with the Department of Electrical and Computer Engineering, Tarbiat Modares University, Tehran, 14115-111, Iran (e-mail: parsa\_rajabi@modares.ac.ir; p.moghayyad@modares.ac.ir; Mohammadreza\_abedi@modares.ac.ir; pazmi@modares.ac.ir; nader.mokari@modares.ac.ir).}
	}
	\markboth{}%
	{ }
	\maketitle

	\begin{abstract}
		Near-field physical-layer authentication (PLA) exploits spatial variations in spherical wavefronts to distinguish legitimate transmitters from impersonators. However, the authentication performance depends on the accuracy of both the stored enrollment pilot and the current verification pilot. This paper investigates joint pilot energy allocation for authentication and range sensing in near-field systems with multiple receive panels. A two-pilot authentication test is developed to accommodate independent variations in complex channel gains across panels. We derive a sharp false rejection (FR) bound for arbitrary legitimate pilot energies and establish a separate threshold for reused enrollment references. Furthermore, the exact high-energy false acceptance (FA) exponent and its optimality under uniform FR control are established. A noncentral chi-square approximation characterizes authentication performance for small spatial displacements. Based on these results, a convex optimization problem is formulated to maximize the worst case FA exponent subject to a Cramér–Rao bound constraint on range estimation. A computable optimality gap is also established for continuous angular sectors. 
		Simulation results at 28 GHz show that the proposed
		joint allocation increases the worst case FA exponent
		by approximately 90.5\% compared with the optimized
		equal-panel allocation. At an alternative position of
		$(6.5\,\mathrm{m},7^\circ)$ and a normalized pilot
		budget of 420, FA decreases from 31.91\% to 2.45\%
		under the same minimum sensing requirement.
	\end{abstract}
	
	
	\maketitle
	
	\section{Introduction}
	\IEEEPARstart{T}{his} paper studies how an uplink receiver should divide pilot energy between enrollment and verification and distribute it across the panels of a near-field array.
	
	Consider a terminal assigned to a fixed service point. A second transmitter lies on the same bearing but at a different range. Wavefront curvature gives the receiver a way to distinguish the two positions. The receiver, however, has only a noisy record of the authorized wavefront. It must also allow the amplitude and phase at each panel to change between packets. A stronger current pilot improves the range estimate. Its value for authentication depends on the accuracy of the stored pilot.
	
	Physical-layer authentication (PLA) exploits
	channel characteristics and radio-frequency
	fingerprints to verify transmitter identity
	\cite{made,rfsurvey}. For correlated fading channels, the analysis in~\cite{ferrante} bounds the attainable pairs of error probabilities. Large arrays offer additional spatial features. These include the power and beamspace patterns of visibility regions~\cite{demirci}, a beamspace reference that tracks terminal motion~\cite{tracking}, and the boundaries of visibility regions~\cite{wang}. In~\cite{demirci2025deep}, a convolutional neural network tracks spatial and temporal variations in visibility regions for PLA. At terahertz (THz) frequencies, the method in~\cite{demirci2026surface} uses power profiles to identify reflecting surfaces.
	
	For uplink authentication, the test in~\cite{vishwanathan2026} correlates spatial signatures extracted from sounding reference signals. Curvature can distinguish users on the same bearing even if they transmit identical sequences. In a backscatter link, delay and wavefront curvature provide a joint signature~\cite{uledi}. The analysis in~\cite{elhassani} quantifies the mismatch between the legitimate steering vector and the field of a second transmitter. A given mismatch can lead to different acceptance probabilities as the noise levels of the two pilots change.
	
	The propagation regimes in which an array can focus at finite depth are characterized in~\cite{primer}. Beam depth depends on aperture geometry~\cite{depth,modular}. For separated subarrays, the bounds in~\cite{yang} quantify the resulting localization accuracy. In dense cell-free networks, distributed antennas can form a virtual array that emulates near-field wideband beamforming~\cite{mylonopoulos2025virtual}. These results explain why the choice of receive panel matters even when the total pilot energy is fixed.
	
	Integrated sensing and communication (ISAC) provides a second use for the current pilot. Near-field ISAC beamforming with extremely large arrays is studied in~\cite{hua,qu2024nearfield,meng}. For extended targets, the design in~\cite{ye2026selection} jointly selects subarrays and designs hybrid beamformers. The survey in~\cite{dai} reviews near-field signal models and sensing with communication waveforms. Two approaches use sensing directly for PLA. In~\cite{tian}, the receiver allocates time and power to sensing and delayed authentication based on carrier frequency offset. In~\cite{bonaventura}, a reconstruction of the surroundings yields a channel knowledge map for position verification. Table~\ref{tab:related} compares the observations and design objectives.
	
	\begin{table}[!b]
		\caption{Observations and design objectives in related work.}
		\label{tab:related}\centering\footnotesize\renewcommand{\arraystretch}{1.14}
		\begin{tabular}{@{}>{\raggedright\arraybackslash}p{.18\columnwidth}>{\raggedright\arraybackslash}p{.76\columnwidth}@{}}
			\toprule
			Reference & Observation or design objective \\ \midrule
			\cite{demirci,wang,demirci2025deep} & Spatial signatures derived from visibility regions across a large array.\\
			\cite{vishwanathan2026} & Correlation of spatial signatures from uplink sounding signals.\\
			\cite{ye2026selection} & Subarray selection and beamforming for extended-target sensing.\\
			\cite{elhassani} & Mismatch between near-field steering vectors when the transmitter changes.\\
			\cite{tian} & Localization accuracy and authentication using a stored carrier-frequency offset.\\
			\cite{bonaventura} & Position verification using a reconstructed channel map.\\
			This work & Two noisy pilots per panel. The allocation maximizes the worst case error exponent subject to a minimum range information requirement.\\
			\bottomrule
		\end{tabular}
	\end{table}
	
	The allocation must balance the value of a reusable reference against the ranging benefit of the current pilot. The receiver considered here fits both pilots to the same spatial direction on each panel. The fit follows from classical low-rank approximation~\cite{vu}. Noisy references also arise in passive detection. For example, the likelihood tests in~\cite{ramirez} use a random signal common to reference and surveillance arrays. In our uplink, two packets with deterministic spatial means arrive at different times. Only the second packet supplies the current range observation. The allocation must account for this difference between the two observations.
	
	We address two sources of uncertainty. The first is the noise in both pilots. We derive a sharp finite-dimensional threshold for false rejection (FR) that holds for every stable panel direction and complex gain. When the receiver reuses a stored pilot, a second threshold protects a prescribed fraction of references uniformly over future legitimate gains.
	
	The second is the location of the alternative transmitter. We derive the exact exponent of false acceptance (FA) at fixed separation. The worst case exponent also holds when the transmitter chooses its location after observing the stored pilots. For displacements that shrink with the inverse square root of the total energy, we quantify the effect of enrollment energy on the limiting acceptance probability.
	
	These results lead to a pilot allocation that maximizes the worst case FA exponent subject to a range-information constraint. An angular derivative bound limits the error from sampling an arc at finitely many bearings. We evaluate both decision errors on simulated complex pilot vectors and measure range accuracy with a separate estimator.
	
	The main contributions of this paper are summarized
	as follows:
	
	\begin{itemize}
		
		\item We develop a near-field PLA framework for
		multi-panel ISAC systems in which both the enrollment
		and verification pilots are noisy. The proposed
		receiver jointly processes the two observations while
		accommodating independent variations in the complex
		channel gains across receive panels.
		
		\item We derive a sharp uniform FR threshold that
		remains valid for arbitrary legitimate pilot energies.
		Furthermore, we establish a separate conditional FR
		guarantee for reused enrollment references under a
		prescribed enrollment outage probability.
		
		\item We establish the exact high-energy FA exponent
		and prove its optimality among authentication tests
		satisfying uniform FR control. We also derive a
		noncentral chi-square limit for small spatial
		displacements, revealing the impact of finite
		enrollment energy on spatial discrimination.
		
		\item We formulate a convex optimization problem
		to jointly allocate pilot energy across receive panels
		and authentication stages while satisfying a range
		estimation Cram\'er--Rao bound (CRB) constraint. We further establish
		computable optimality bounds over continuous angular
		sectors and evaluate the proposed allocation through
		Monte Carlo simulations.
		
	\end{itemize}
	
	The simulation codes used to generate the numerical
	results are publicly available in \cite{rajabi2026simulation}.
	
	\section{System Model}
	This section describes the two pilot observations, the changes allowed between packets, and the sensing task. Bold lowercase letters denote vectors, and bold uppercase letters denote matrices. Brackets with an index select a vector entry or a matrix element. We use $\mathbb R$ and $\mathbb C$ for the real and complex fields. The superscripts $\mathsf T$ and $H$ denote the transpose and the conjugate transpose, respectively. We write $\norm{\cdot}$ for the Euclidean norm and $\norm{\cdot}_{\Fro}$ for the Frobenius norm. For a complex scalar, $|\cdot|$ denotes magnitude. For any positive integer $m$, $\bm I_m$ is the $m\times m$ identity matrix. We write $\CN(\bm\mu,\bm\Sigma)$ for a proper complex Gaussian distribution with mean $\bm\mu\in\mathbb C^m$ and covariance $\bm\Sigma\in\mathbb C^{m\times m}$. The symbols $\Pr$ and $\ln$ denote probability and the natural logarithm, respectively.
	
	\subsection{One uplink and two pilot observations}
	The base station has $J$ receive panels. Panel $j\in\{1,\ldots,J\}$ has $m_j\ge2$ elements. Its $i$th element, $i\in\{1,\ldots,m_j\}$, has coordinate $s_{ji}$ along the array axis, measured from a common origin. Sums over $j$ include all panels, and sums over $i$ include all elements of the indicated panel. The array has $M=\sum_jm_j$ elements in total. A source at $\pp=(r,\theta)^{\mathsf T}\in\mathbb R^2$ has range $r>0$ from the origin and bearing $\theta$ measured from broadside. We denote the source-to-element distance by $d_{ji}(\pp)$ and the narrowband panel response by $\bm h_j(\pp)\in\mathbb C^{m_j}$. Let $R_0$ be a reference distance, $\lambda$ the wavelength, $\kappa=2\pi/\lambda$ the wavenumber, and $\mathrm{i}$ the imaginary unit. All source-to-element distances are positive. The spherical-wave model gives
	\begin{align}
		d_{ji}(\pp)&=\sqrt{r^2+s_{ji}^2-2rs_{ji}\sin\theta},\label{eq:dist}\\
		[\bm h_j(\pp)]_i&=\frac{R_0}{\sqrt{m_j}\,d_{ji}(\pp)}
		\exp[-\mathrm i\kappa(d_{ji}(\pp)-r)].\label{eq:h}
	\end{align}
	The panel gain absorbs the common propagation phase. The factor $1/\sqrt{m_j}$ in~\eqref{eq:h} sets the reference energy scale for each panel. We assume calibrated isotropic elements, free-space line-of-sight propagation, negligible mutual coupling, and known noise power after filtering. If a panel has a known nonsingular noise covariance, the receiver can whiten its measurements and apply the same transformation to the channel. The analysis assumes independent noise across panels.
	
	The receiver switches panels or assigns each panel a separate pilot interval, called a dwell. We measure transmit energy in units of a fixed reference energy. Each sounding uses one panel. An array that observes all panels in parallel during a single dwell would have a different budget.
	
	Let $B>0$ be the normalized energy budget for one enrollment and one verification. Panel $j$ receives fractions $e_j\ge0$ and $f_j\ge0$ of this budget at enrollment and verification, respectively. The schedules $\ee=(e_1,\ldots,e_J)^{\mathsf T}$ and $\ff=(f_1,\ldots,f_J)^{\mathsf T}$ belong to $\mathbb R^J$ and satisfy $\sum_j(e_j+f_j)=1$. Long coherent dwells or adjustable pilot power allow continuous energy shares.
	
	Enrollment is trusted. The legitimate spatial direction within each panel remains stable between packets, but each panel may experience its own change in amplitude and phase. The current pilot serves as the preamble of an uplink data packet. We assume that the complex channel remains constant over the preamble and payload. The same ISAC preamble supports coherent data reception and cooperative range estimation with unknown bearing. All packet error probabilities refer to active transmissions that contain a pilot.
	
	Let $\pp_0=(r_0,\theta_0)^{\mathsf T}$ be the authorized service point, with range $r_0$ and bearing $\theta_0$. Define the unit response $\bm u_j(\pp)=\bm h_j(\pp)/\norm{\bm h_j(\pp)}\in\mathbb C^{m_j}$ and set $\bm u_{j0}=\bm u_j(\pp_0)$. For stage $\iota\in\{0,1\}$, where 0 denotes enrollment and 1 denotes verification, let $g_{\iota j}\in\mathbb C$ be the panel gain. The noise vectors $\bm n_{\iota j}\in\mathbb C^{m_j}$ are independent across stages and panels, with $\bm n_{\iota j}\sim\CN(\bm 0,\bm I_{m_j})$. The stored and current pilot observations, denoted by $\bm z_j,\yy_j\in\mathbb C^{m_j}$, satisfy
	\begin{align}
		\bm z_j&=\sqrt{Be_j}\,g_{0j}\bm h_j(\pp_0)+\bm n_{0j},\label{eq:z}\\
		\yy_j&=\sqrt{Bf_j}\,g_{1j}\bm h_j(\pp)+\bm n_{1j}.\label{eq:y}
	\end{align}
	For $f_j>0$, the data receiver estimates the effective channel $g_{1j}\bm h_j(\pp)$ by least squares. The estimate $\widehat{\bm h}_{1j}=\yy_j/\sqrt{Bf_j}\in\mathbb C^{m_j}$ has mean squared error $1/(Bf_j)$ per complex element by~\eqref{eq:y}. The receiver integrates coherently within each dwell.
	
\begin{figure}[!t]
		\centering
		\includegraphics[width=\columnwidth]{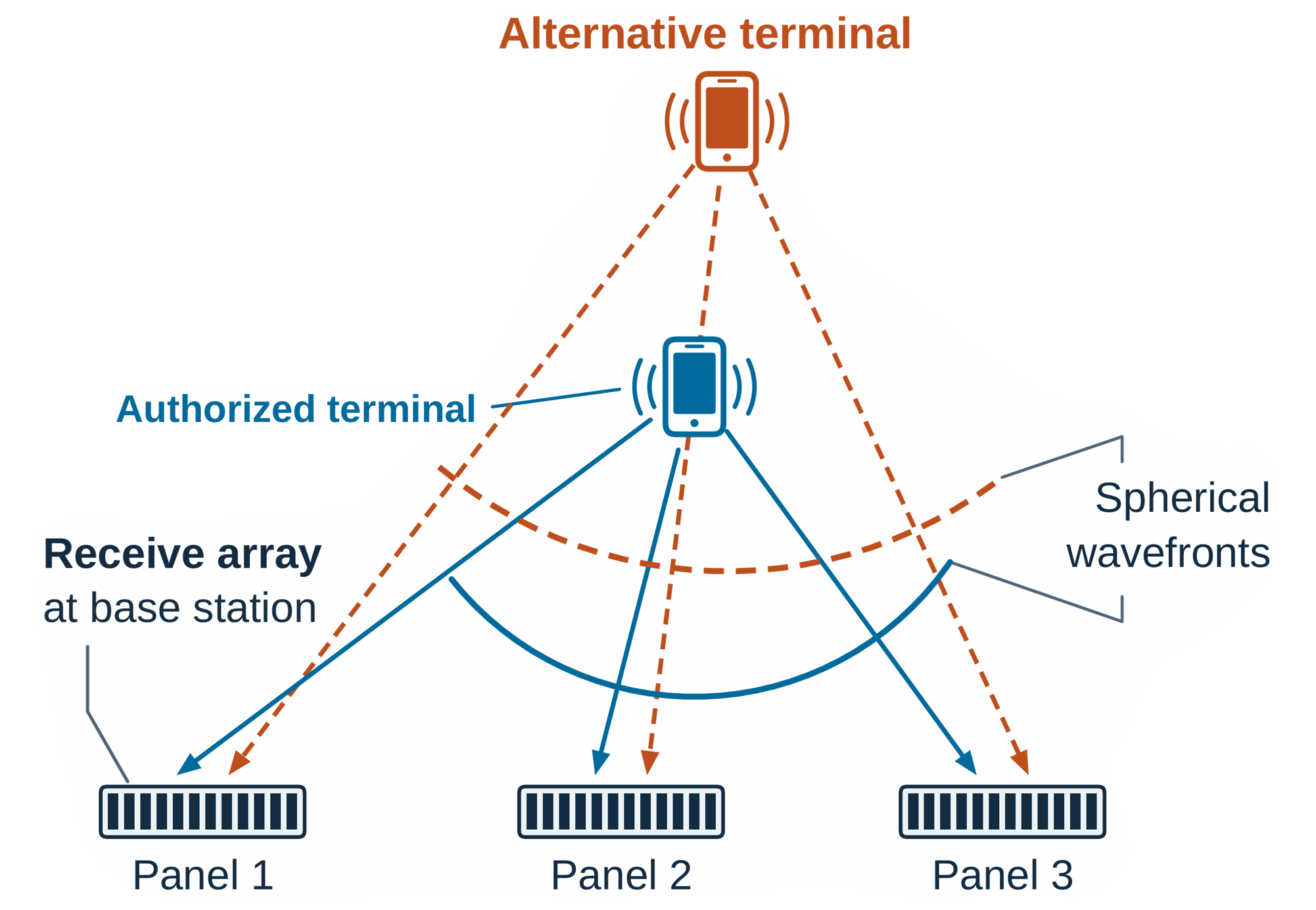}
		\caption{Near-field uplink and pilot allocation for three receive panels.
			The solid blue and dashed orange paths show the authorized and alternative terminals, respectively. Both lie on the same bearing, but their wavefronts have different curvatures. Only one terminal sends the current pilot. Panel $j$ uses energies $Be_j$ and $Bf_j$ for enrollment and verification. The receiver compares the two pilots for authentication and estimates range from the current pilot. The geometry is schematic.}
		\label{fig:system}
	\end{figure}

	Under the authorized hypothesis $\mathcal H_0$, the current terminal is at $\pp_0$. In the propagation model, the two means on panel $j$ are collinear with $\bm u_{j0}$. For calibration, we allow a larger family. Let $\bm u_j^{\rm true}\in\mathbb C^{m_j}$ be any fixed unit vector. Both authorized means may be arbitrary complex multiples of $\bm u_j^{\rm true}$. This includes a stable multipath signature. Under the alternative hypothesis $\mathcal H_1$, enrollment remains trusted and the current source occupies a position $\pp$ in a specified nonempty compact set $\mathcal P\subset\mathbb R^2$. Figure~\ref{fig:system} illustrates the two hypotheses and the energy split across stages.

	\begin{figure}[t]
		\centering
		\includegraphics[width=\columnwidth]{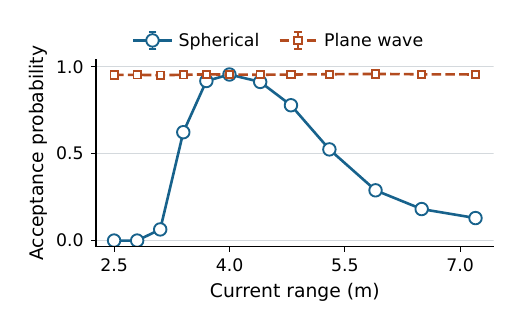}
		\caption{Acceptance probability versus current transmitter range at a common bearing of $7^\circ$. Blue open circles with a solid line represent spherical waves. Orange open squares with a dashed line represent plane waves with range attenuation. Each point uses 22\,000 packets at $7^\circ$ with $B=420$ divided equally among all six dwells. Bars give 95\% binomial intervals. Acceptance at 4~m is correct. At other ranges it is FA.}
		\label{fig:geometry}
	\end{figure}
	
	\subsection{Receiver information and alternative positions}
	For population calibration under $\mathcal H_0$, the spatial direction and gains are fixed or independent of the measurement noise. The gains may have arbitrary magnitudes. For allocation, let $a_j$ and $b_j(\pp)$ denote the nominal received energies per unit of allocated energy at enrollment and verification, respectively. They are
	\begin{equation}
		a_j=|g_{0j}|^2\norm{\bm h_j(\pp_0)}^2,\qquad
		b_j(\pp)=|g_{1j}|^2\norm{\bm h_j(\pp)}^2.\label{eq:ab}
	\end{equation}
	These coefficients specify the link budget for an active transmitter. When the gains are known only within intervals, the design can use lower bounds on the coefficients. Write $b_{j0}=b_j(\pp_0)$ for the current coefficient evaluated with the authorized gain at $\pp_0$. The range estimator uses the calibrated response in~\eqref{eq:h}. The PLA statistic uses only the measured pilots. A stable reflection may therefore preserve the common direction while changing the accuracy of the range estimate.
	
	For a given pair of means, let $P_{\FR}$ denote the probability of rejecting an authorized packet and $P_{\FA}$ the probability of accepting an alternative packet. Thus
	\[
	P_{\FR}=\Pr(\mathrm{reject}\mid\mathcal H_0),\qquad
	P_{\FA}=\Pr(\mathrm{accept}\mid\mathcal H_1).
	\]
	Both probabilities average over independent enrollment and verification noise unless we condition on a stored reference.
	
	The alternative consists of one active source with the specified spatial response, arbitrary panel phases, and the stated link budget. The FA exponent vanishes if the signal can disappear at every panel or if another source reproduces all authorized panel directions. The test verifies consistency with a physical origin within this model. A co-located device, a relay, or an unrestricted transmit array requires a different model.
	
	\section{Problem Formulation}
	In this section, we derive the receiver threshold, characterize its errors at two spatial scales, and use the resulting error exponent to allocate pilot energy under a sensing constraint.
	
	\subsection{A sharp threshold for two noisy observations}
	For each panel, collect the observations in $\bm Y_j=[\bm z_j,\yy_j]\in\mathbb C^{m_j\times2}$. Let $\mathcal M$ denote the set of tuples of matrices of these dimensions with rank at most one in each panel. The squared Frobenius norm of a tuple is the sum of the squared Frobenius norms of its members. We write $\dist$ for distance in this norm and $\sigma_2$ for the smaller singular value of a two-column matrix. Given a threshold $\tau\ge0$, compute the statistic $T$ and apply the following rule.
	\begin{equation}
		T=\dist^2((\bm Y_j)_j,\mathcal M)=\sum_{j=1}^J\sigma_2^2(\bm Y_j).
		\label{eq:test}
	\end{equation}
	Accept the packet if $T\le\tau$ and reject it otherwise. The identity in~\eqref{eq:test} follows from the best rank-one approximation theorem. Maximizing the Gaussian likelihood over $\mathcal M$ gives a value proportional to $\exp(-T)$. The maximum over unrestricted mean matrices is constant. Thus~\eqref{eq:test} is the generalized likelihood-ratio test against the unrestricted alternative. Each panel requires two squared norms and one inner product. The total cost grows linearly with $M$. The test retains the length of the stored vector, so two references with the same direction but different lengths can give different decisions.
	
	Let $k_j=m_j-1$ be the dimension orthogonal to the authorized direction in panel $j$, and let $K=\sum_jk_j=M-J$. For shape $k>0$, denote the distribution and quantile functions of a unit-scale gamma variable by $F_k$ and $F_k^{-1}$, respectively. Each panel contributes the smaller eigenvalue of a complex noncentral Wishart matrix. The following bound avoids evaluating its full distribution.
	
	\begin{theorem}[Uniform FR threshold]\label{th:size}
		Let $\bm\Xi_j\in\mathbb C^{m_j\times2}$ be the mean of $\bm Y_j$. Write $\Pr_{(\bm\Xi_j)_j}$ for probability under this tuple of means. For a target FR probability $\alpha\in(0,1)$, the threshold $\tau_\alpha=F_K^{-1}(1-\alpha)$ satisfies
		\begin{equation}
			\sup_{(\bm\Xi_j)_j\in\mathcal M}
			\Pr_{(\bm\Xi_j)_j}\{T>\tau_\alpha\}=\alpha.\label{eq:size}
		\end{equation}
		The rejection probability approaches this supremum as the largest singular value of every panel mean tends to infinity.
	\end{theorem}
	\begin{IEEEproof}
		Fix a panel with $m=m_j$ elements and suppress its index. Write $\bm Y=\bm Y_j$. Apply a deterministic unitary rotation to the columns so that only the first rotated column can have a nonzero mean. Denote the rotated columns by $\bm x_1,\bm x_2\in\mathbb C^m$. They are independent and $\bm x_2\sim\CN(\bm 0,\bm I_m)$. Define the first-column energy $Z=\norm{\bm x_1}^2$, the projected energy $V=|\bm x_1^H\bm x_2|^2/Z$, and the residual $U=\norm{\bm x_2}^2-V$. The event $Z=0$ has probability zero. Conditional on $\bm x_1$, orthogonal Gaussian projections give independent $U$ and $V$ with unit-scale gamma shapes $m-1$ and 1, respectively. In particular, $V$ is exponential with mean one. These laws do not depend on $\bm x_1$, so $U,V,Z$ are mutually independent. The Schur complement of $\bm Y^H\bm Y-\tau\bm I_2$ gives
		\begin{equation}
			\{\sigma_2^2(\bm Y)>\tau\}=
			\left\{Z>\tau,\quad U>\tau+\frac{\tau V}{Z-\tau}\right\}.\label{eq:schur}
		\end{equation}
		It follows that $\sigma_2^2(\bm Y)\le U$ for each realization. Let $U_j$ denote this residual in panel $j$. Independence across panels gives $T\le\sum_j U_j$, where the sum has distribution $F_K$. As the Frobenius norm of each mean matrix tends to infinity, the corresponding $Z$ tends to infinity in probability. Equation~\eqref{eq:schur} then yields the independent gamma limits. Their sum attains the limiting rejection probability in~\eqref{eq:size}.
	\end{IEEEproof}
	
	A receiver that projects the current pilot onto the orthogonal complement of the stored pilot treats the stored direction as exact. With finite enrollment energy, that direction differs from the true one almost surely. As legitimate verification energy increases, the resulting residual energy grows in proportion to it and eventually exceeds any fixed ceiling. The joint fit in~\eqref{eq:test} can instead follow the more accurate column. The population bound in~\eqref{eq:size} holds throughout this change in energy.
	
	A stored reference leads to a different question. How often will the receiver reject a legitimate packet if it uses the same reference for every decision? Let $\bm Q_j^{\rm true}=\bm I_{m_j}-\bm u_j^{\rm true}(\bm u_j^{\rm true})^H\in\mathbb C^{m_j\times m_j}$ project onto the orthogonal complement of the true direction. Denote the enrollment energy in this complement by $U_{j,\rm ref}=\norm{\bm Q_j^{\rm true}\bm z_j}^2$. For a fixed tuple of stored pilots, $T$ converges in probability to $\sum_j U_{j,\rm ref}$ as the authorized signal energy grows without bound in every current panel. To see this, take the current pilot as the first column in~\eqref{eq:schur}. Its normalized direction approaches the true direction up to a phase. The smaller eigenvalue therefore tends to the energy of the stored pilot perpendicular to that direction.
	
	Across enrollments, the $U_{j,\rm ref}$ are independent unit-scale gamma variables of shapes $k_j$. At the threshold of Theorem~\ref{th:size}, a fraction $\alpha$ of references thus have a limiting conditional FR probability of one. For the other references the limit is zero, apart from the zero-probability event $\sum_jU_{j,\rm ref}=\tau_\alpha$.
	
	The receiver can trade some discrimination at finite energy for a guarantee on reused references. Choose an enrollment outage probability $\delta\in(0,1)$ and a target conditional FR probability $\varepsilon\in(0,1)$. For panel $j$, set the residual quantile $\eta_j=F_{k_j}^{-1}((1-\delta)^{1/J})$. The event $U_{j,\rm ref}\le\eta_j$ for all $j$ has probability $1-\delta$. Only the analysis uses the unknown directions in this event. For an exponential moment parameter $\beta\in(0,1)$ and a noise weight $\omega\in[0,1]$, define a panel log-moment bound $\Lambda_j$ and a reuse threshold $\tau_{\rm reuse}$ by
	\begin{align}
		\Lambda_j(\beta,\omega)&=-k_j\ln(1-\beta\omega)
		+\frac{\beta(1-\omega)\eta_j}{1-\beta\omega},\nonumber\\
		\tau_{\rm reuse}&=\inf_{0<\beta<1}
		\frac{\ln(1/\varepsilon)+\sum_j\max_{0\le\omega\le1}\Lambda_j(\beta,\omega)}{\beta}.\label{eq:reuse}
	\end{align}
	For a set of stored tuples of probability at least $1-\delta$, the conditional probability $\Pr(T>\tau_{\rm reuse}\mid(\bm z_j)_j,\mathcal H_0)$ is at most $\varepsilon$. The bound holds uniformly over legitimate current gains, including gains chosen after enrollment. Evaluating the quotient at any feasible $\beta$ gives a conservative threshold.
	
	To prove the claim, write the parallel components as $\varphi_{0j}=(\bm u_j^{\rm true})^H\bm z_j$ and $\varphi_{1j}=(\bm u_j^{\rm true})^H\yy_j$. Condition on the stored pilots and the current parallel components. Define a unit vector $\bm{\varpi}_j\in\mathbb C^2$ and the weight $\omega_j$ by
	\[
	\bm{\varpi}_j=\frac{(\varphi_{1j},-\varphi_{0j})^{\mathsf T}}
	{\sqrt{|\varphi_{0j}|^2+|\varphi_{1j}|^2}},\qquad
	\omega_j=|[\bm{\varpi}_j]_2|^2 .
	\]
	If both components vanish, either coordinate vector suffices. This event has probability zero. The choice of $\bm{\varpi}_j$ cancels the parallel component. By the variational definition of a singular value, $\sigma_2^2(\bm Y_j)\le\norm{\bm Y_j\bm{\varpi}_j}^2$. In an orthonormal basis of the complement, the conditional covariance of this column is $\omega_j\bm I_{k_j}$ and its squared conditional mean norm is $(1-\omega_j)U_{j,\rm ref}$.
	
	The perpendicular components of the current noise are independent of all parallel components. On the stated enrollment event, the logarithm of the exponential moment of the squared column norm is at most $\Lambda_j(\beta,\omega_j)$. Direct differentiation gives the maximizing weight $(1-(1-\beta)\eta_j/k_j)/\beta$, clipped to $[0,1]$. Maximizing over the weight in each panel, multiplying the moment bounds, and applying Markov's inequality to the exponential gives~\eqref{eq:reuse}. The same set of references works for all legitimate gains. Choosing $\max\{\tau_\alpha,\tau_{\rm reuse}\}$ also keeps the population FR probability at or below $\alpha$.
	\subsection{Fixed and shrinking position separations}
	We now use the spatial response in~\eqref{eq:h}. The authorized direction is $\bm u_{j0}$, so the projector for this model is $\bm Q_j=\bm I_{m_j}-\bm u_{j0}\bm u_{j0}^H\in\mathbb C^{m_j\times m_j}$. The receiver still uses only the observations in~\eqref{eq:test}.
	For a candidate position $\pp$, let $A_j=a_je_j$ and $D_j=b_j(\pp)f_j$ be the enrollment and current received energies per unit of total budget. The squared spatial overlap is $c_j(\pp)=|\bm u_{j0}^H\bm u_j(\pp)|^2$. For generic energies $A,D\ge0$ and squared overlap $c\in[0,1]$, define the panel contribution $\psi$ and total separation $\mathcal E_{\pp}$ by
	\begin{align}
		\psi(A,D,c)&=\tfrac12\left(A+D-
		\sqrt{(A-D)^2+4ADc}\right),\label{eq:d}\\
		\mathcal E_{\pp}(\ee,\ff)&=\sum_{j=1}^J \psi(A_j,D_j,c_j(\pp)).\label{eq:score}
	\end{align}
	At unit total budget, the Gram matrix of the two noiseless columns in panel $j$ has diagonal entries $A_j,D_j$. The squared magnitude of its off-diagonal entry is $A_jD_jc_j(\pp)$. Its smaller eigenvalue is~\eqref{eq:d}. Hence $B\mathcal E_{\pp}$ is the squared distance of the joint mean to $\mathcal M$. A panel contributes zero if either pilot receives zero energy, even for orthogonal spatial directions. For $c=0$, the contribution is the smaller of the two energies. Spatial separation alone therefore cannot determine the allocation.
	
	\begin{theorem}[FA exponent and converse]\label{th:rate}
		Fix $\ee,\ff$ and the array dimensions as $B$ increases. Suppose the energy coefficients and responses are continuous on $\mathcal P$. For this fixed allocation, suppress the arguments $\ee,\ff$ and write $\mathcal E_*=\min_{\pp\in\mathcal P}\mathcal E_{\pp}$. A selection rule $\mathcal S$ may choose the current position in $\mathcal P$ and the panel phases after observing all stored pilots, before the independent current noise is added. Write $P_{\FA}(B,\mathcal S)$ for the corresponding FA probability. At the threshold of Theorem~\ref{th:size}, the rule in~\eqref{eq:test} satisfies
		\begin{equation}
			\lim_{B\to\infty}-\frac1B\ln \sup_{\mathcal S} P_{\FA}(B,\mathcal S)=\mathcal E_* .\label{eq:exponent}
		\end{equation}
		For a fixed position, the exponent is $\mathcal E_{\pp}$. Among all receivers with FR probability at most $\alpha$ uniformly on $\mathcal M$, this test attains the largest worst case exponent.
	\end{theorem}
	\begin{IEEEproof}
		Let $\bm N=([\bm n_{0j},\bm n_{1j}])_{j=1}^J$ be the tuple of noise matrices, with member $j$ of size $m_j\times2$. Distance to a closed set is 1-Lipschitz. With $(x)_+=\max\{x,0\}$ denoting the positive part of a real number $x$, acceptance implies
		\begin{equation}
			\norm{\bm N}_{\Fro}\ge(\sqrt{B\mathcal E_*}-\sqrt{\tau_\alpha})_+ .\label{eq:tube}
		\end{equation}
		The inequality holds for every allowed selection, including those made after enrollment. The squared noise norm has the unit-scale gamma law with shape $2M$. Let $\tau_{\rm noise}=(\sqrt{B\mathcal E_*}-\sqrt{\tau_\alpha})_+^2$ be the corresponding energy threshold. Then $\sup_{\mathcal S}P_{\FA}(B,\mathcal S)\le 1-F_{2M}(\tau_{\rm noise})$. For $\mathcal E_*>0$, the logarithm of this tail divided by $B$ tends to $-\mathcal E_*$ because an integer-shape gamma tail is an exponential times a polynomial.
		
		For the converse, fix a minimizing position and the panel phases. The resulting mean has a nearest null mean in $\mathcal M$ at distance $\sqrt{B\mathcal E_*}$. When $\mathcal E_*>0$, the Neyman--Pearson lemma~\cite{liNP} gives a test along the real direction of the mean difference. The noise variance along this real unit direction is $1/2$. Let $\Phi$ and $\Phi^{-1}$ be the standard normal distribution and quantile functions. Any receiver that controls FR at level $\alpha$ uniformly over $\mathcal M$ must accept this alternative with probability at least
		\begin{equation}
			\Phi\!\left(\Phi^{-1}(1-\alpha)-\sqrt{2B\mathcal E_*}\right).\label{eq:converse}
		\end{equation}
		This lower bound has exponent $\mathcal E_*$. If $\mathcal E_*=0$, the distributions coincide and the FR constraint gives the same bound, $1-\alpha$. The class of selection rules includes the fixed minimizing position. The two bounds therefore give~\eqref{eq:exponent}, including the case in which $\mathcal P$ contains a single position.
	\end{IEEEproof}
	
	The converse applies to receivers that protect all stable directions under $\mathcal H_0$. This family includes the nearest rank-one approximation, whose first column can differ from the noiseless enrolled channel. Knowledge of the exact authorized manifold, gain, or received power allows a smaller null family. Theorem~\ref{th:rate} concerns the population exponent. At finite energy, an adaptive choice and a fixed choice can give different FA probabilities.
	
	Using lower bounds on the coefficients in~\eqref{eq:ab} gives a conservative exponent because $\psi$ is nondecreasing in each energy. The bound is exact when the lower bounds are jointly attainable at a minimizing position.
	
	The same argument gives a bound for a family of incident fields. Suppose the current unit direction in panel $j$ lies in a known nonzero subspace $\mathcal V_j\subseteq\mathbb C^{m_j}$ for a given class of locations. Let $\underline b_j>0$ be a lower bound on $b_j(\pp)$ in this class and let $\bm P_{\mathcal V_j}\in\mathbb C^{m_j\times m_j}$ project orthogonally onto $\mathcal V_j$. Define the subspace bound $\mathcal E_{\rm sub}$ by
	\begin{equation}
		\mathcal E_{\mathrm{sub}}=\sum_j \psi\!\left(a_je_j,\underline b_j f_j,
		\norm{\bm P_{\mathcal V_j}\bm u_{j0}}^2\right).\label{eq:subspace}
	\end{equation}
	The FA exponent is at least $\mathcal E_{\rm sub}$. By the Cauchy--Schwarz inequality, the squared projection bounds every feasible overlap from above. Equation~\eqref{eq:d} is nonincreasing in overlap and nondecreasing in energy. The argument also covers a known span of multiple incident fields. Shared physical coefficients across panels may make the bound strict. Independent panel choices that attain both extrema give equality. The cone formulation below applies to a finite collection of these classes. The continuous bound in~\eqref{eq:L} applies to the single-source arcs in the experiments.
	
	We next consider positions that approach the authorized point as the energy increases. Let $\bm v=(v_r,v_\theta)^{\mathsf T}\in\mathbb R^2$ be a fixed vector of scaled range and bearing displacements, and define the local position $\pp_B=\pp_0+\bm v/\sqrt B$. Let $\partial_r$ and $\partial_\theta$ denote partial derivatives with respect to range and bearing. The response Jacobian is $\bm{\mathcal J}_j=[\partial_r\bm u_j,\partial_\theta\bm u_j]_{\pp_0}\in\mathbb C^{m_j\times2}$. With $\Re$ denoting the real part, define the symmetric matrix $\bm G_j\in\mathbb R^{2\times2}$ by
	\begin{equation}
		\bm G_j=\Re(\bm{\mathcal J}_j^H\bm Q_j\bm{\mathcal J}_j).\label{eq:G}
	\end{equation}
	The projection removes changes in the response that a complex gain can absorb. Let $D_{j0}=b_{j0}f_j$ and assume that $b_j(\pp_B)f_j\to D_{j0}$ as $B\to\infty$. Assume $A_j+D_{j0}>0$ in every panel. The matrix $\bm W\in\mathbb R^{2\times2}$ weights the projected derivatives by both pilot energies,
	\begin{equation}
		\bm W=\sum_{j=1}^J \frac{A_jD_{j0}}{A_j+D_{j0}}\bm G_j .\label{eq:W}
	\end{equation}
	
	\begin{proposition}[Local acceptance law]\label{pr:local}
		Assume the panel responses are twice continuously differentiable near $\pp_0$ and the preceding energy conditions hold. Let $\chi'^2_n(\lambda_{\rm nc})$ denote a noncentral chi-square variable with $n$ degrees of freedom and noncentrality $\lambda_{\rm nc}$. Write $\xrightarrow{\mathcal D}$ for convergence in distribution. For deterministic positions $\pp_B$, we have
		\begin{equation}
			2T\ \xrightarrow{\mathcal D}\ 
			\chi'^2_{2K}(2\bm v^{\mathsf T}\bm W\bm v).\label{eq:local}
		\end{equation}
		Evaluating the limiting distribution function at $2\tau_\alpha$ gives the limiting acceptance probability.
	\end{proposition}
	\begin{IEEEproof}
		Remove the scalar phases of the two columns independently. At unit budget, the limiting row of coefficients for panel $j$ is $(\sqrt{A_j},\sqrt{D_{j0}})$. Choose the second column of the right unitary rotation proportional to $(\sqrt{D_{j0}},-\sqrt{A_j})^{\mathsf T}$, which is orthogonal to this row. If the current energy varies with $B$, use the actual coefficient $\sqrt{b_j(\pp_B)f_j}$ in the rotation. Only convergence of its magnitude is needed.
		
		After rotation, the first column has norm of order $\sqrt B$ and its direction tends to $\bm u_{j0}$. A Taylor expansion of the response gives a displacement term of order one in the second column. Any derivative of the scalar gain lies along $\bm u_{j0}$ and vanishes under projection. The orthogonal component of the second column therefore converges in distribution to complex Gaussian noise with identity covariance on the $k_j$-dimensional complement and a deterministic mean of
		$-\sqrt{A_jD_{j0}/(A_j+D_{j0})}\,\bm Q_j\bm{\mathcal J}_j\bm v$.
		The smaller Gram eigenvalue differs from the squared orthogonal residual by a term that tends to zero in probability. Their ratio equals the squared norm of the first column divided by the larger eigenvalue. This ratio tends to one. Twice the squared residual has a noncentral chi-square limit. Adding the independent panel contributions and their noncentralities gives~\eqref{eq:local}.
	\end{IEEEproof}
	
	The same matrix appears in the expansion of~\eqref{eq:d}. Let $\Delta\pp=(\Delta r,\Delta\theta)^{\mathsf T}$ denote a small change in range and bearing. Write $o$ and $O$ for terms of smaller order and of at most the indicated order, respectively. As $\Delta\pp\to\bm 0$ and $c\to1$, respectively, the two expansions are
	\begin{align*}
		1-c_j(\pp_0+\Delta\pp)
		&=\Delta\pp^{\mathsf T}\bm G_j\Delta\pp+o(\norm{\Delta\pp}^2),\\
		\psi(A,D,c)&=\frac{AD}{A+D}(1-c)+O((1-c)^2)
	\end{align*}
	for $A+D>0$. Equation~\eqref{eq:local} also gives the probability of crossing the decision threshold. When both pilot energies are equal and positive, the weight in~\eqref{eq:W} is half the weight for a perfectly known reference at the same current energy. As the current energy alone grows, this weight approaches the enrollment energy.
	
	The range entry of $\bm G_j$ separates amplitude and phase effects. The labels $r$ and $\theta$ index the first and second rows and columns of position-dependent matrices, respectively. In a fixed panel, let $w_i=|[\bm u_{j0}]_i|^2$ be the normalized intensity of element $i$. For real element values $\upsilon_i$, define the weighted variance as $\operatorname{Var}_w(\upsilon_i)=\sum_i w_i(\upsilon_i-\sum_{i'}w_{i'}\upsilon_{i'})^2$, where both indices run over that panel. Differentiating~\eqref{eq:h} and projecting gives
	\begin{equation}
		[\bm G_j]_{rr}
		=\operatorname{Var}_w\!\left(\frac{\partial_r d_{ji}}{d_{ji}}\right)
		+\kappa^2\operatorname{Var}_w(\partial_r d_{ji}),\label{eq:rangephys}
	\end{equation}
	where $\partial_r d_{ji}=(r-s_{ji}\sin\theta)/d_{ji}$. All terms are evaluated at $\pp_0$. The first variance measures variation in the logarithmic amplitude derivative across the panel. The second measures the spread of phase slopes after scaling by $\kappa^2$. A phase change common to a panel contributes zero variance regardless of the spacing between panels. In the plane-wave model with amplitude proportional to $1/r$, the unit response at a fixed bearing is independent of range. The radial contribution in~\eqref{eq:local} and the FA exponent at a common bearing both vanish.
	
	\subsection{Pilot allocation subject to range information}
	The sensing receiver estimates the current position with an unknown complex gain in each panel. The derivatives with respect to the real and imaginary parts of the gain are proportional to $\bm u_{j0}$ and $\mathrm{i}\bm u_{j0}$. Eliminating these nuisance parameters from the Gaussian Fisher information projects the position derivatives onto the range of $\bm Q_j$. The resulting Fisher information matrix $\bm{\mathcal I}(\ff)\in\mathbb R^{2\times2}$ per unit of $B$, evaluated at the authorized position, is
	\begin{equation}
		\bm{\mathcal I}(\ff)=2\sum_j b_{j0}f_j\bm G_j .\label{eq:fisher}
	\end{equation}
	The same projected derivatives enter localization bounds for subarrays~\cite{yang}. Enrollment concerns a previous packet at a certified point. We use only the current packet for sensing. When $[\bm{\mathcal I}]_{\theta\theta}>0$, eliminating the unknown bearing gives the equivalent range information $\mathcal I_r(\ff)$,
	\begin{equation}
		\mathcal I_r(\ff)=[\bm{\mathcal I}]_{rr}
		-\frac{[\bm{\mathcal I}]_{r\theta}^2}{[\bm{\mathcal I}]_{\theta\theta}}.\label{eq:schurf}
	\end{equation}
	For $\mathcal I_r>0$, the local CRB~\cite{wangNISE} on the variance of an unbiased range estimate is $1/(B\mathcal I_r)$. Let $\gamma\ge0$ denote the required range information per unit of budget. For $\gamma>0$, requiring $\mathcal I_r\ge\gamma$ limits the CRB to $1/(B\gamma)$. The achieved error also depends on the estimator.
	
	The budget includes one enrollment for each verified packet. Amortizing enrollment over several packets would change the objective even if the receiver used~\eqref{eq:reuse}. Let $q\in[0,1/(2J))$ be the minimum share for each panel in each stage, and let $t\in\mathbb R$ be an auxiliary variable
	representing a lower bound on the FA exponent
	over all adversarial positions in $\mathcal P$. We use $\diag$ to form a diagonal matrix and $\succeq0$ to denote positive semidefiniteness. The pilot allocation solves
	\begin{equation}
		\begin{aligned}
			\underset{\ee,\ff,t}{\operatorname{maximize}}\quad & t\\
			\text{subject to}\quad
			&t\le\mathcal E_{\pp}(\ee,\ff),\qquad \pp\in\mathcal P,\\
			&\bm{\mathcal I}(\ff)-\diag(\gamma,0)\succeq0,\\
			&e_j,f_j\ge q\quad (j=1,\ldots,J),\\
			&\sum_{j=1}^J(e_j+f_j)=1 .
		\end{aligned}\label{eq:opt}
	\end{equation}
	For positive bearing information, the Schur complement shows that the matrix constraint is equivalent to $\mathcal I_r\ge\gamma$. A target $\zeta>0$ for the mean squared channel estimation error per element requires $f_j\ge1/(B\zeta)$. In the simulations, the positive floor $q$ enforces this requirement for $\zeta=1/(Bq)$.
	
	\begin{theorem}[Convex design and angular certification]\label{th:design}
		For finite $\mathcal P$, problem~\eqref{eq:opt} admits a second-order cone formulation~\cite{leSOCP}. When $\mathcal P$ is a union of fixed-radius arcs, restricting the problem to any finite subset gives an upper bound on the optimum. Let $\mathcal R$ denote the finite set of arc radii and $\Theta_r$ the sampled bearings at radius $r$. Let $L(r,\ff)$ bound the angular variation of the separation on the arc of radius $r$. Specifically, assume $\mathcal E_{(r,\theta)}$ is Lipschitz continuous in $\theta$ with $|\partial_\theta\mathcal E_{(r,\theta)}|\le L(r,\ff)$ wherever the derivative exists. Use a mesh on each arc that includes both endpoints. Let $\Delta_{\rm mesh}$ be the largest gap between consecutive bearings across these meshes. For any feasible allocation, a lower bound on its worst case exponent is
		\begin{equation}
			\min_{r\in\mathcal R}\left\{\min_{\theta\in\Theta_r}\mathcal E_{(r,\theta)}(\ee,\ff)
			-\tfrac12L(r,\ff)\Delta_{\rm mesh}\right\},\label{eq:mesh}
		\end{equation}
		where~\eqref{eq:L} below gives an explicit slope bound for~\eqref{eq:h}.
	\end{theorem}
	\begin{IEEEproof}
		For a fixed panel and position, introduce a real auxiliary variable $t_{\rm aux}$ to bound its contribution from below. The constraint $t_{\rm aux}\le\psi(A,D,c)$ is equivalent to
		\begin{equation}
			\left\|\begin{bmatrix}\sqrt c\,(A+D)\\
				\sqrt{1-c}\,(A-D)\end{bmatrix}\right\|
			\le A+D-2t_{\rm aux} .\label{eq:cone}
		\end{equation}
		The vector inside the norm and the right-hand side are affine in $A,D,t_{\rm aux}$. Introduce one such variable per panel and position. At every position, constrain $t$ to be at most the sum of those variables over the panels. The real $2\times2$ positive-semidefinite constraint also has a second-order cone representation. Dropping position constraints relaxes the maximization problem. For the lower bound, every point lies within $\Delta_{\rm mesh}/2$ of a sampled bearing on its arc. The Lipschitz bound gives~\eqref{eq:mesh}.
	\end{IEEEproof}
	
	For unit gain magnitudes along an arc, let $X_j=\max_i|s_{ji}|$ be the largest absolute coordinate in panel $j$ and let $\Delta s_j=\max_i s_{ji}-\min_i s_{ji}$ be its width. Assume the distance lower bound $d_{\min,j}=r-X_j$ is positive. At this radius, define the slope bounds $\alpha_{d,j}=rX_j/d_{\min,j}^2$ and $\beta_{d,j}=r^2(r+X_j)/d_{\min,j}^3$. The contribution $L_j(r)$ of each panel and the combined bound are
	\begin{align}
		L_j(r)&=\left(\frac{R_0}{d_{\min,j}}\right)^2
		\left(2\alpha_{d,j}+\sqrt{\alpha_{d,j}^2+
			\left(\frac{\kappa \Delta s_j \beta_{d,j}}{2}\right)^2}\right),\nonumber\\
		L(r,\ff)&=\sum_j f_j L_j(r).\label{eq:L}
	\end{align}
	To establish this bound, sum the two noiseless outer products at unit budget in the panel's element space. The second largest eigenvalue of the sum is $\psi(A,D,c)$, including when the two directions are collinear. Its change is bounded by the spectral norm of the change in the current outer product. Per unit of $f_j$, that product is $b_j\bm u_j\bm u_j^H$. With primes denoting angular derivatives, the spectral norm of its derivative is at most
	\[
	|b'_j|+b_j\norm{(\bm I_{m_j}-\bm u_j\bm u_j^H)\bm u'_j}.
	\]
	The coefficient satisfies $b_j\le(R_0/d_{\min,j})^2$ and $|b'_j|\le2b_j \alpha_{d,j}$. The magnitude of the logarithmic amplitude derivative is at most $\alpha_{d,j}$. The angular derivative of path length is $\partial_\theta d_{ji}=-rs_{ji}\cos\theta/d_{ji}$. Its derivative with respect to the element coordinate has magnitude at most $\beta_{d,j}$. Thus the weighted standard deviation of $\partial_\theta d_{ji}$ within the panel is at most $\Delta s_j \beta_{d,j}/2$. Adding the amplitude and phase variances as in~\eqref{eq:rangephys} gives~\eqref{eq:L}. The eigenvalue perturbation bound continues to hold at eigenvalue crossings.
	
	The algorithm starts with five bearings per arc. It uses supporting planes of the concave functions $\mathcal E_{\pp}$ and $\mathcal I_r$ to solve each finite problem. Each linear relaxation gives an upper bound. If a trial allocation misses the sensing target, the algorithm interpolates toward the allocation that maximizes~\eqref{eq:schurf} over the allowed dwell fractions. This gives a feasible candidate and a lower bound for the finite problem. On each arc, it finds the bearing with the smallest exponent on a dense mesh. If the upper bound exceeds the smallest mesh value by $5\times10^{-7}$ or more, it adds these bearings to the finite problem and solves it again. For the final allocation, subtracting~\eqref{eq:mesh} from the relaxation upper bound gives a gap that includes angular discretization. We solve the linear programs and compute the bounds in floating-point arithmetic.
	
	\section{Simulation}\label{sec:sim}
	This section compares the predicted and measured error probabilities, evaluates the pilot allocation, and measures the root-mean-square error (RMSE) of a range estimator. Table~\ref{tab:settings} gives the common settings. 
	We also share our code in \cite{rajabi2026simulation}.
	Let $\mathcal I_{\max}=0.39690\,\mathrm m^{-2}$ be the largest feasible value of $\mathcal I_r$ under the dwell constraints. We specify the required information as a fraction $\rho=\gamma/\mathcal I_{\max}$. The allocation may provide more than this minimum.
	
	Except in the plane-wave, equal-received-energy, and reflection experiments, we use the spherical responses in~\eqref{eq:dist}--\eqref{eq:y} with unit gain magnitudes. The enrollment phases are zero. The current phases are $(0.25,-0.90,0.53)$ rad in panel order. The test is invariant to these phases. We use radians in all calculations. The packet experiments use fixed source positions. Equation~\eqref{eq:tube} covers adaptive selection.
	
	In direct simulations, the real and imaginary noise components are independent Gaussian variables of variance $1/2$ per element. We report pointwise 95\% Clopper--Pearson intervals for binomial observations~\cite{buCP}. Some intervals are narrower than the markers. Lines between empirical estimates guide the eye. To display small probabilities and zero counts together, we use a shifted logarithmic scale in Figs.~\ref{fig:fr}(a) and~\ref{fig:design}(b). For an empirical probability or interval endpoint $p_{\rm plot}$, the vertical coordinate is $\log_{10}(1+10^5p_{\rm plot})$. Tick labels give the original probabilities. A zero count thus appears at zero with its upper confidence limit.
	
	\begin{table}[t]
		\centering\caption{Physical and numerical settings. Energy is normalized by the post-integration noise scale.}
		\label{tab:settings}\footnotesize\renewcommand{\arraystretch}{1.13}
		\begin{tabular}{@{}>{\raggedright\arraybackslash}p{.48\columnwidth}>{\raggedright\arraybackslash}p{.47\columnwidth}@{}}\toprule
			Quantity & Value \\ \midrule
			Carrier, array, element spacing & 28~GHz, $J=3$, $m_j=12$, $\lambda/2$\\
			Panel centers, in meters & $-0.83,\ -0.04,\ 0.68$ \\
			Authorized point, reference distance & $(4\,\mathrm m,7^\circ)$, $R_0=4\,\mathrm m$\\
			Alternative radii, bearing interval & $2.65,\ 6.5$ m, $[3^\circ,11^\circ]$ at each\\
			FR limit, gamma shape, threshold & $\alpha=0.05$, $K=33$, $\tau_\alpha=42.98245$\\
			Minimum energy share per dwell & $q=0.02$\\
			Evaluation mesh & 32\,769 bearings per arc\\
			Finite design tolerance & $2\times10^{-7}$ in exponent units\\
			\bottomrule\end{tabular}
	\end{table}
	
	\subsection{Range discrimination and reference uncertainty}
	In Fig.~\ref{fig:geometry}, we fix the bearing at $7^\circ$, split $B=420$ equally among the six dwells, and vary only the current range. The plane-wave model retains the nominal $1/r$ attenuation and uses the phase $\kappa s_{ji}\sin\theta$. Both models give about 95.5\% acceptance at the authorized range of 4~m. At 6.5~m, acceptance falls to 18.13\% for spherical waves and remains at 95.64\% for plane waves. Attenuation alone cannot explain this difference. The weaker received field at large ranges also helps explain why acceptance can fall more slowly for an outward displacement than for an inward displacement.
	
	\begin{figure}[t]
		\centering\panel{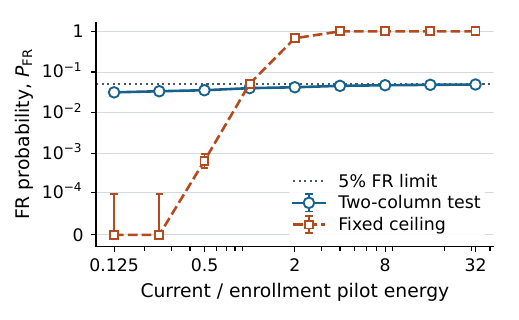}\\[-.3ex]\panel{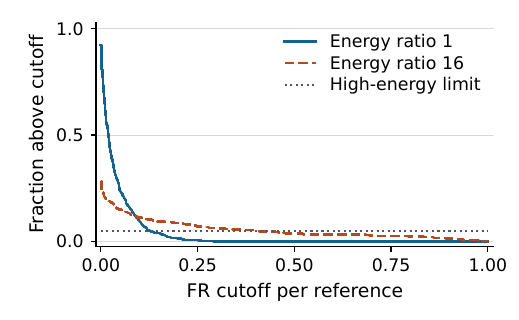}
		\caption{FR for fresh and reused enrollment pilots. (a) Blue open circles with a solid line show the two-column test. Orange open squares with a dashed line show the fixed ceiling. The dotted gray line marks 5\% FR. Bars are 95\% intervals from 40\,000 independent pairs. The energy ratio is logarithmic. The shifted logarithmic probability axis includes the two zero counts at ratios 0.125 and 0.25. (b) Each step gives the fraction of 450 references for which the observed FR fraction over 700 packets exceeds the horizontal cutoff. Blue solid and orange dashed steps correspond to energy ratios 1 and 16. The gray dotted line gives the high-energy limit for cutoffs strictly between 0 and 1.}
		\label{fig:fr}
	\end{figure}
	
	In Fig.~\ref{fig:fr}(a), we divide 90 units of enrollment energy equally among the panels and vary the ratio of current to enrollment energy. For comparison, define the residual relative to the stored pilots as
	\[
	R_{\perp}=\sum_j\left(\norm{\yy_j}^2-
	\frac{|\bm z_j^H\yy_j|^2}{\norm{\bm z_j}^2}\right).
	\]
	We set a fixed ceiling of 73.779 on $R_{\perp}$. This is the empirical 95th percentile from 110\,000 independent authorized pairs at a ratio of one. As the current pilot grows stronger, the error in the stored direction dominates the residual.
	
	Figure~\ref{fig:fr}(b) shows how often a given reference leads to rejection at the population threshold $\tau_\alpha$. At a ratio of 16, the median FR fraction is zero, yet the 95th percentile is about 40\%. Each fraction is based on 700 packets. For $\delta=\varepsilon=0.05$,~\eqref{eq:reuse} gives $\tau_{\rm reuse}=64.02$. At each ratio, all 450 references yielded zero rejections in 700 packets per reference at this threshold. Packets that share a reference are dependent, so a binomial interval based on all packets pooled together would be misleading.
	
	We also compare two angular receivers at equal received energies. We scale the near and far responses in each panel to the authorized norm. All positions use $B=420$ and equal pilot shares. Define the aligned energy as $S=\sum_j\norm{\yy_j}^2-R_{\perp}$. The first receiver uses an energy gate $S_{\min}$ and a slope $\xi>0$. It accepts if $S\ge S_{\min}$ and $R_{\perp}\le\xi S$.
	
	We assign an independent enrollment outage probability of $1-0.99^{1/J}$ to each panel and a tail probability of 0.02 to each of the two current-packet tests. Let $\ell$ be the smallest of the panel quantiles of $|\bm u_{j0}^H\bm z_j|^2/\norm{\bm z_j}^2$ at that outage probability. Resolving $\bm z_j$ into components parallel and orthogonal to $\bm u_{j0}$ gives independent noncentral and central gamma energies for these quantiles. All overlaps exceed $\ell$ with probability at least 0.99. For authorized received energy $E=B\sum_j b_{j0}f_j$, the gate is the 0.02 quantile of $\tfrac12\chi'^2_{2J}(2\ell E)$. To bound the other tail, choose $\xi>(1-\ell)/\ell$ and an exponential moment parameter $0<\nu<\ell-(1-\ell)/\xi$. On the overlap event, an upper bound on the probability of $R_{\perp}>\xi S$ is
	\begin{equation}
		\frac{\exp\{E[(1-\ell)\nu/(1-\nu)-\ell\xi\nu/(1+\xi\nu)]\}}
		{(1-\nu)^K(1+\xi\nu)^J}.\label{eq:baseline}
	\end{equation}
	The gate is $S_{\min}=114.63$. Setting the infimum over $\nu$ in~\eqref{eq:baseline} to 0.02 gives $\xi=1.0221$. The second receiver accepts when $R_{\perp}/S\le0.48265$. We fitted this threshold to 5\% FR using 80\,000 independent authorized pairs at this operating point. For both receivers, the calibration and evaluation samples are disjoint.
	
	\begin{table}[t]
		\centering\caption{Error probabilities at equal received energies, in percent. Each entry uses 60\,000 packets. The near and far alternatives have the authorized bearing.}
		\label{tab:receiver}\footnotesize\renewcommand{\arraystretch}{1.13}
		\begin{tabular}{@{}lrrr@{}}\toprule
			Receiver & FR at 4 m & FA at 2.65 m & FA at 6.5 m\\\midrule
			Two-column test & 4.698 & 0.005 & 0.458\\
			Energy-gated cone & 0.015 & 16.680 & 70.123\\
			Reuse-calibrated two-column & $0^{\mathrm a}$ & 3.693 & 42.722\\
			Point-calibrated angle & 5.058 & $0^{\mathrm a}$ & 0.368\\
			\bottomrule\end{tabular}\\[2pt]
		\parbox{.98\columnwidth}{\footnotesize $^{\mathrm a}$No errors occurred in 60\,000 trials. The two-sided 95\% interval has an upper endpoint of 0.0062\%, rounded upward.}
	\end{table}
	
	Table~\ref{tab:receiver} shows the cost of protecting individual references. At 6.5~m, replacing the population threshold with the reuse threshold raises FA from 0.458\% to 42.722\%. The energy-gated cone uses little of its FR allowance. The angle test calibrated at a single point achieves slightly lower FA than the two-column test at 6.5~m, but rejects more authorized packets. The comparison therefore depends on the operating point. Theorem~\ref{th:size} requires neither a separate calibration sample nor a lower bound on authorized power.
	
	\subsection{Local power and the fixed-separation exponent}
\begin{figure}[t]
		\centering\panel{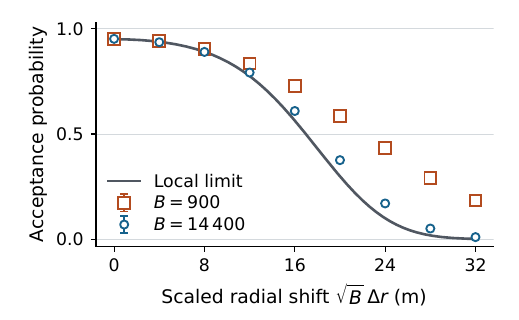}\\[-.3ex]\panel{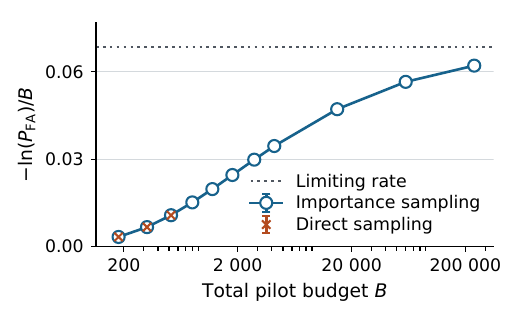}
		\caption{Two spatial scales. (a) The solid gray curve shows the limiting acceptance probability for a radial displacement. Orange open squares ($B=900$) and blue open circles ($B=14\,400$) use 26\,000 packets per point. Bars give 95\% binomial intervals. (b) At $(6.5\,\mathrm m,7^\circ)$, the joint design uses $\rho=0.60$. Blue open circles with a solid line give normalized rates from 120\,000 importance samples per point. Orange crosses at $B=180,320,520$ give rates from 400\,000 direct trials each. The two estimates nearly coincide. The dotted gray line is the fixed-position limit. Bars show approximate 95\% intervals from batch means for circles and transformed binomial intervals for crosses. The budget axis is logarithmic.}
		\label{fig:laws}
	\end{figure}

	Figure~\ref{fig:laws}(a) uses equal shares and a purely radial shift. The range--range entry $[\bm W]_{rr}$ is $0.03602\,\mathrm m^{-2}$ in this geometry. At $v_r=16$ m,~\eqref{eq:local} predicts an acceptance probability of 0.564. The observations give 0.729 at $B=900$ and 0.609 at $B=14\,400$. The corresponding physical displacements are 0.533 and 0.133 m. A first-order local approximation at the larger displacement would appreciably overstate the receiver's discrimination.
	
	For Fig.~\ref{fig:laws}(b), we use the joint allocation at $\rho=0.60$. Direct sampling becomes impractical as FA decreases. We therefore change the sampling distribution while retaining the same test. Let $\sigma_{1j}\ge\sigma_{2j}$ be the singular values of the noiseless mean of $\bm Y_j$. Express each matrix in the left and right singular bases of its mean. Stack the last $m_j-1$ entries of each rotated second column into $\bm y_{\rm tilt}\in\mathbb C^K$. Let $\bm\mu_{\rm tilt}\in\mathbb C^K$ be its nominal mean and $E_2=\norm{\bm\mu_{\rm tilt}}^2=\sum_j\sigma_{2j}^2$. We draw $\bm y_{\rm tilt}$ from $\CN(\vartheta\bm\mu_{\rm tilt},\vartheta\bm I_K)$ with scale factor
	\begin{equation}
		\vartheta=\min\!\left(1,\frac{2\tau_\alpha}{K+\sqrt{K^2+4\tau_\alpha E_2}}\right).
	\end{equation}
	All other coordinates retain their nominal distributions. Each accepted sample receives the exact ratio of the nominal density to the sampling density,
	\[
	\vartheta^K\exp\!\left(\frac{\norm{\bm y_{\rm tilt}-\vartheta\bm\mu_{\rm tilt}}^2}{\vartheta}
	-\norm{\bm y_{\rm tilt}-\bm\mu_{\rm tilt}}^2\right).
	\]
	Each decision still uses both received columns. We use 60 independent batches of 2000 packets to estimate the probability and its standard error. Each of the three direct checks uses 400\,000 fresh packets from a separate random stream.
	
	At $B=520$, the importance estimate of 0.00364 lies within the direct interval $[0.00350,0.00388]$. At $B=4200$, the normalized rate $-\ln(P_{\FA})/B$ is 0.0345, about half its limiting value of 0.06855. At $B=240\,000$, it reaches 0.0621. We use this last budget to assess convergence. The limiting exponent alone would give an inaccurate estimate of the packet error probability at moderate energy.
	
	\subsection{Resource allocation, sensing, and channel drift}
\begin{figure}[t]
		\centering\panel{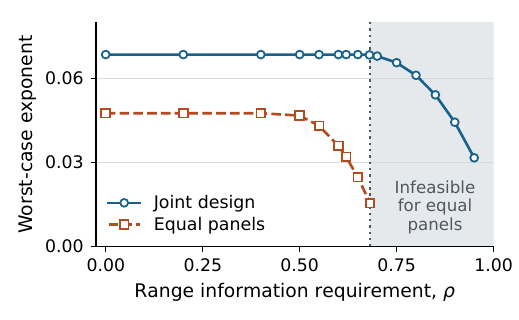}\\[-.3ex]\panel{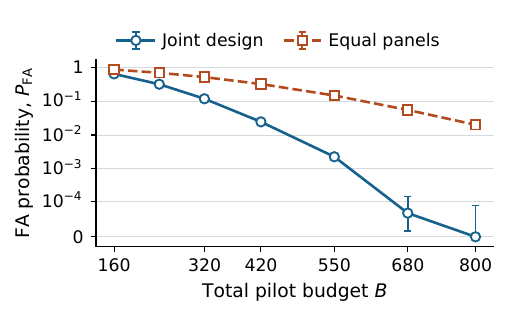}
		\caption{Pilot allocation over two arcs. Blue open circles and a solid line denote joint allocation. Orange open squares and a dashed line denote equal panel shares with an optimized stage split. (a) The blue curve gives certified lower bounds. The orange curve gives mesh estimates up to the dotted gray feasibility boundary. The shaded region is infeasible for equal shares. (b) Each point uses 50\,000 packets at $(6.5\,\mathrm m,7^\circ)$ under the same minimum requirement $\rho=0.60$. Bars show 95\% binomial intervals on a shifted logarithmic scale. At $B=800$, the joint design accepted no packets. The blue circle is at zero and the bar extends to $7.38\times10^{-5}$.}
		\label{fig:design}
	\end{figure}

	For the same budget and sensing requirement, the benchmark divides energy equally among panels within each stage. It selects the fraction of energy for the current packet by a one-dimensional search with 129 bearings per arc. We evaluate that allocation at 32\,769 bearings per arc. As a check, we repeated the one-dimensional optimization on this dense mesh. The largest change in the evaluated exponent was below $10^{-9}$ across the feasible test points. The joint design in Fig.~\ref{fig:design}(a) uses the lower bound in~\eqref{eq:mesh}. The gap to the relaxation upper bound is below $2.71\times10^{-5}$ at each plotted requirement. The upper bound restricts the alternative positions to a finite set. The lower bound accounts for every bearing between mesh points.
	
	The equal-panel curve has a physical endpoint. Let $\bm 1_J\in\mathbb R^J$ be the vector of ones. Enrollment uses at least a fraction $Jq$ of the total energy. Since~\eqref{eq:schurf} is homogeneous of degree one in $\ff$, the largest feasible requirement for equal panel shares is
	\[
	\rho_{\rm eq}=
	\frac{(1-Jq)\mathcal I_r(\bm 1_J/J)}{\mathcal I_{\max}}
	\simeq 0.68142.
	\]
	At this endpoint all enrollment shares equal $q$. Evaluating this allocation on the dense mesh gives an exponent of 0.01553.
	
	\begin{figure}[t]
		\centering\panel{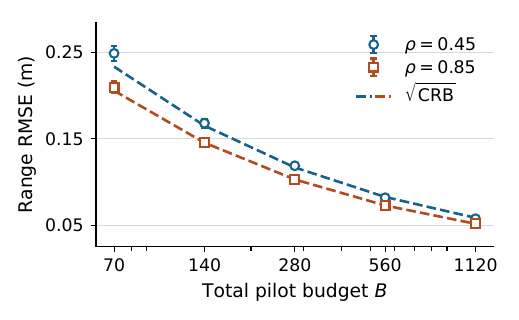}\\[-.3ex]\panel{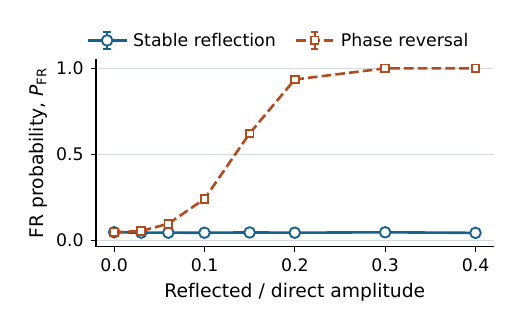}
		\caption{Range accuracy and sensitivity to a reflection. (a) Blue open circles ($\rho=0.45$) and orange open squares ($\rho=0.85$) give range RMSE from 2240 current packets per point. Dashed curves of the same colors give the square roots of the respective CRBs. Bars extend 1.96 estimated standard errors in each direction. The budget axis is logarithmic. (b) At $B=600$ with equal shares, blue open circles with a solid line denote a stable reflection. Orange open squares with a dashed line denote a phase change of $\pi$ between pilots. Bars give 95\% binomial intervals from 26\,000 authorized pairs per point.}
		\label{fig:sensing}
	\end{figure}
	
	For $\rho=0.60$, the computed schedules $\ee^\star$ and $\ff^\star$ for enrollment and verification are, in order of increasing panel coordinate and rounded to four decimal places,
	\begin{equation*}
		\begin{aligned}
			\ee^\star&=(0.1871,\,0.0200,\,0.1660)^{\mathsf T},\\
			\ff^\star&=(0.3188,\,0.0200,\,0.2882)^{\mathsf T} .
		\end{aligned}
	\end{equation*}
	The joint allocation delivers $\mathcal I_r=0.26168\,\mathrm m^{-2}$, or 65.93\% of $\mathcal I_{\max}$. The equal-panel allocation meets the 60\% requirement with equality. The joint design assigns the central panel its minimum share in both stages. At the authorized point, its radial information per unit of current energy is $0.00147\,\mathrm m^{-2}$. The two outer panels provide $0.429$ and $0.434\,\mathrm m^{-2}$. Their range--bearing cross terms also have opposite signs. Using both panels helps distinguish a change in bearing from a change in range. Equal shares direct more current energy to the central panel and leave less for enrollment. The benchmark spends 82.77\% of the budget on the current packet, compared with 62.69\% for the joint design.
	
	At this requirement, the continuous optimum for the joint design lies between 0.068515 and 0.068535, with both endpoints rounded outward. For equal panel shares, a mesh with one quarter of the angular spacing gives bounds of 0.035961 and 0.035967. We obtain the upper bound by maximizing the minimum of the angular supporting lines with respect to the stage split.
	
	Figure~\ref{fig:design}(b) compares the two schedules at $(6.5\,\mathrm m,7^\circ)$. We fixed the position before the trials and included every packet. At $B=420$, the joint design accepts 1226 of 50\,000 packets (2.45\%), with a 95\% interval of $[2.32,2.59]\%$. The benchmark accepts 15\,955 of 50\,000 packets (31.91\%), with an interval of $[31.50,32.32]\%$. These probabilities apply to a single position and budget. The guarantee over all bearings concerns the exponent. Once the sensing requirement exceeds the information delivered by the unconstrained allocation, further increases reduce the guaranteed exponent. At $\rho=0.85$, it falls to about 0.05415.

	The estimator in Fig.~\ref{fig:sensing}(a) searches ranges from 2.4 to 6.8~m and bearings from $3^\circ$ to $11^\circ$. After maximizing over the unknown gains, the log-likelihood is, up to an additive constant,
	\[
	\sum_{j=1}^J|\bm u_j(\pp)^H\yy_j|^2.
	\]
	We maximize this expression on an initial grid of 23 ranges and 21 bearings. We refine a $5\times5$ grid around the best point three times, dividing each spacing by four and clipping the grid to the search region at each step. At $B=280$, increasing $\rho$ from 0.45 to 0.85 reduces the range RMSE from 0.119 to 0.103~m. The corresponding square roots of the CRBs are 0.117 and 0.103~m. Both sampling variability and bias from the bounded search affect comparisons close to the bound.
	
	Figure~\ref{fig:sensing}(b) tests the effect of a changing reflection at the authorized point. We model a specular path by the exact response to a virtual source at $(3.5\,\mathrm m,-12^\circ)$. In each panel, we scale the reflected component to a fraction of the direct-path norm and add the two fields coherently. We set $B=600$ and use equal shares. A static reflection preserves the common direction. At a reflected-to-direct amplitude ratio of 0.10, reversing the reflection phase between stages raises FR from 4.58\% to 24.18\%. Thus a change in the reflected path can cause rejection even when the terminal stays at its authorized position. A guarantee under such changes would require independent recalibration or an explicit model of channel drift.
	
	\section{Conclusion}
	This paper investigated joint pilot energy allocation for near-field PLA and range sensing under noisy enrollment. A two-pilot authentication framework was developed to accommodate independent variations in complex channel gains across receive panels. Sharp FR guarantees, the exact high-energy FA exponent, and a local characterization of spatial discrimination were established. Based on these analytical results, a convex optimization framework was formulated to jointly allocate enrollment and verification energy while satisfying a range estimation CRB constraint. The proposed allocation increased the worst case FA exponent by approximately 90.5\% compared with the optimized equal-panel allocation. At an alternative position of $(6.5\,\mathrm{m},7^\circ)$ and a normalized pilot budget of 420, simulation results showed that FA decreased from 31.91\% to 2.45\% under the same minimum sensing requirement. The results also highlighted the importance of enrollment quality and spatial channel stability in achieving reliable authentication.

	\bibliographystyle{IEEEtran}
	\bibliography{references}
\end{document}